\documentclass[twocolumn]{aastex63}
\usepackage{multirow}
\usepackage[figuresright]{rotating}
\usepackage{subfigure}
\usepackage{epic,eepic}
\usepackage{graphicx}
\usepackage{longtable}
\usepackage{float}
\usepackage{lineno}
\usepackage{pifont}
\usepackage{gensymb}
\usepackage{multirow}
\usepackage{amsmath}
\usepackage{color}

\shorttitle{}
\shortauthors{Zhao et al.}

\begin{document}

\title{Comment on ``The dark companion of J0008+0128 need not be a supermassive neutron star"}


\author[0009-0005-5459-7433]{Xinlin Zhao}
\affiliation{Department of Physics and Chongqing Key Laboratory for Strongly Coupled Physics, Chongqing University, Chongqing, 401331, China}

\author[0000-0003-3116-5038]{Song Wang}
\affiliation{National Astronomical Observatories, Chinese Academy of Sciences, Beijing 100101, China}
\affiliation{Institute for Frontiers in Astronomy and Astrophysics, Beijing Normal University, Beijing 102206, China}

\author[0000-0002-2419-9590]{Xiaohong Yang}
\affiliation{Department of Physics and Chongqing Key Laboratory for Strongly Coupled Physics, Chongqing University, Chongqing, 401331, China}

\author[0000-0002-2874-2706]{Jifeng Liu}
\affiliation{National Astronomical Observatories, Chinese Academy of Sciences, Beijing 100101, China}
\affiliation{School of Astronomy and Space Science, University of Chinese Academy of Sciences, Beijing 100049, China}
\affiliation{New Cornerstone Science Laboratory, National Astronomical Observatories, Chinese Academy of Sciences, Beijing 100101, China}

\begin{abstract}

Recently, Stevenson (2026) suggested that the dark companion of J0008+0128 need not be a supermassive neutron star.
In this comment, we present a more comprehensive analysis of the masses of the visible star and the neutron star in J0008+0128.
Based on the APOKASC-3 sample, we find that DistMass, as used by Stevenson (2026),  systematically underestimates the masses of giants.
Therefore, for an individual giant, the gravitational mass derived from well-calibrated atmospheric parameters is more reliable than the DistMass estimate.
In addition, using the {\it Gaia} DR4 epoch astrometry, we performed a joint fit of the astrometric and RV data, obtaining an inclination of $\sim$94$^{\rm o}$ and a neutron star mass of $1.7$--$2.5\,M_{\odot}$, with a best estimate of $2\pm0.1\,M_{\odot}$.
Consequently, J0008+0128 remains a strong candidate for hosting a supermassive neutron star.

\end{abstract}

\section{Overview of J0008+0128}

In \cite{2026SciA...12g3307Z}, using data from LAMOST, APOGEE, and {\it Gaia}, we identified J0008+0128 as a wide, low-eccentricity binary system ($P=1218\pm3$ days, $e=0.09\pm0.01$) comprising a red giant and a supermassive ($>2 M_{\odot}$) neutron star.
Based on the atmospheric parameters from APOGEE and LAMOST, the visible star in J0008+0128 is a K-type giant with a mass ranging from $1.2$ to $2.7\,M_{\odot}$, with a best mass estimate of $1.67^{+0.15}_{-0.15}\ M_\odot$.
Combining the {\it Gaia} astrometry with our radial velocity measurements, we derived an inclination angle of $73^{\rm o} \pm 11^{\rm o}$ and a companion with a mass of $1.8$--$2.8\,M_{\odot}$ (best-fit $2.2^{+0.14}_{-0.13}\,M_{\odot}$), indicating it is likely a supermassive neutron star or a low-mass black hole.


\cite{stevenson2026darkcompanionj00080128need} argued that the neutron star in J0008+0128 need not be supermassive, since they obtained a lower mass estimate for the visible star than the value reported by \cite{2026SciA...12g3307Z}. 
Three approaches were adopted to estimate the mass of the visible star:
(1) \citet{stevenson2026darkcompanionj00080128need} used the DistMass catalog \citep{2024AJ....167...73S} to estimate the mass of the visible star in J0008+0128 by selecting stars with similar atmospheric parameters and taking the median of their masses. This yields a mass of $\sim1.22\,M_{\odot}$.
(2) \citet{stevenson2026darkcompanionj00080128need} used the StarHorse results \citep{2023A&A...673A.155Q}, deriving a mass of $\sim1.15\,M_{\odot}$ and a distance of 1.32 kpc.
(3) \citet{stevenson2026darkcompanionj00080128need} performed isochrone fitting using MIST, adopting a fixed metallicity of [Fe/H]$=-0.25$, and derived a mass of $1.3\pm0.16\,M_{\odot}$.

We agree that the mass of the giant is crucial for estimating the mass of the neutron star.
However, we have several concerns about the results of \cite{stevenson2026darkcompanionj00080128need}.
First, the mass returned by DistMass is the median mass of giants with similar atmospheric parameters. 
Whether such a median mass can accurately represent the mass of an individual giant is questionable.
Second, StarHorse is a Bayesian isochrone-fitting tool that incorporates multiple photometric and spectroscopic inputs. However, the uncertainties of atmospheric parameters in spectroscopic survey catalogs are usually small. For example, the [Fe/H] uncertainty for J0008+0128 in APOGEE DR17 is only 0.01 dex, which is quite unreliable.
In addition, the distance (1320 pc) derived by StarHorse is significantly smaller than both the Gaia DR3 value (1423 pc) and our result (1464 pc) for J0008+0128. 
The reliability of this value is difficult to assess, since \cite{stevenson2026darkcompanionj00080128need} did not discuss it in detail.
Third, \cite{stevenson2026darkcompanionj00080128need} fixed the metallicity ([Fe/H]) of the giant in their stellar model fitting, which yielded a lower mass for the visible star and a smaller distance. 
As noted in our previous work \citep{2026SciA...12g3307Z}, the atmospheric parameters of giants are difficult to measure precisely, so evolutionary masses derived with a fixed metallicity may not be appropriate.

\section{Mass analysis of the visible star}

\begin{figure}
    \center
    \includegraphics[width=0.48\textwidth]{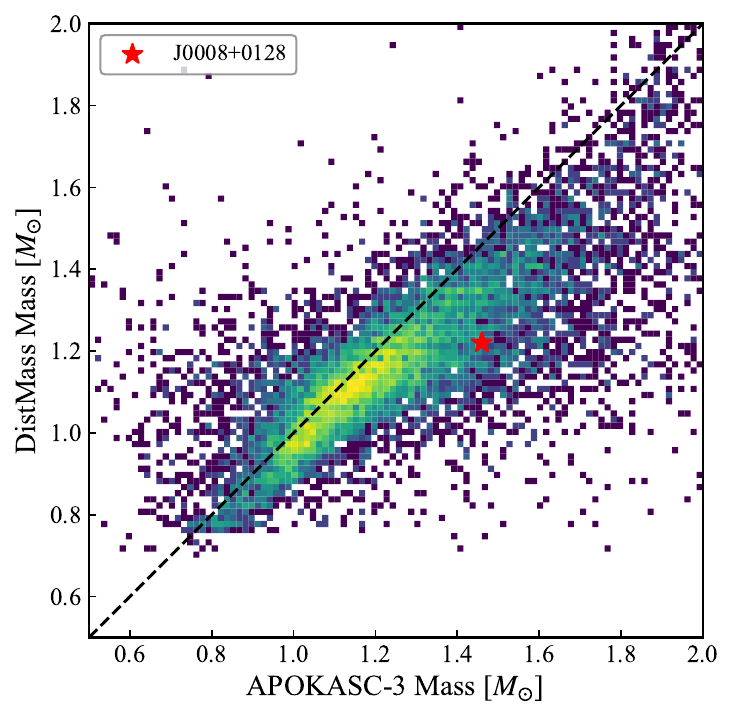}
    \caption{Comparison between the mass estimates from DistMass and the asteroseismic masses for our sample. For J0008+0128, the x-axis value corresponds to its gravitational mass from APOGEE DR17, rather than from APOKASC-3 catalog.} 
    \label{compare_mass.fig}
\end{figure}

In this section, we presented a detailed mass analysis of the giant in J0008+0128.
First, we checked whether DistMass can provide accurate mass estimates for individual giant.
We selected giants with asteroseismic mass measurements from APOKASC-3 catalog \citep{Pinsonneault_2025} as our sample.
Following \cite{stevenson2026darkcompanionj00080128need}, we applied DistMass to estimate the mass of each giant, within an error range of $\pm80$ K in $T_{\rm eff}$, $\pm0.07$ dex in $\log g$, and $\pm0.1$ dex in $\rm [Fe/H]$ and $\rm [C/N]$.
Figure \ref{compare_mass.fig} compares the mass estimates from DistMass with the asteroseismic masses. 
It can be clearly seen that there is a systematic underestimation in the masses estimated by DistMass.
Thus, we concluded that DistMass cannot provide accurate mass estimates for individual giant.

Second, the lower mass and smaller distance obtained by \cite{stevenson2026darkcompanionj00080128need} from stellar evolution models mainly result from fixing the metallicity of the visible star throughout the fitting.
In contrast, \cite{2026SciA...12g3307Z} treated the metallicity as a free parameter (inside the error range of 0.1 dex) when estimating the evolutionary mass of the visible star, and obtained a distance consistent with Gaia DR3 and a larger evolutionary mass than that of \cite{stevenson2026darkcompanionj00080128need}.
For a giant, an uncertainty of $\sim0.1$ dex in $\log g$ and $\rm [Fe/H]$ is the best achievable from spectroscopic measurements. 
Thus, we considered it inappropriate to fix the metallicity in the stellar evolution model fitting.

Additionally, binary interaction and mass transfer may have occurred during the evolution of J0008+0128. Therefore, the evolutionary mass derived from single-star evolution models may not be accurate, and in \citet{2026SciA...12g3307Z} we instead adopted the gravitational mass estimate.


Overall, compared with the mass estimates from DistMass and from stellar evolution models, we think the gravitational mass estimated in \cite{2026SciA...12g3307Z} remains the most reliable estimate currently available for the giant in J0008+0128.

\section{Updated mass determination of the neutron star}

In addition to the mass of the visible star, the orbital inclination is another key factor in determining the mass of the unseen compact object.
Based on the epoch astrometry of {\it Gaia} DR4, the \textit{nss\_two\_body\_orbit} (NTBO) table yields an orbital inclination of $94.39^{\circ}\pm0.45^{\circ}$ for J0008+0128, slightly higher than the estimate of \cite{2026SciA...12g3307Z} ($73^{\circ}\pm11^{\circ}$).

In this section, we constrained the mass of the neutron star by performing a joint fit to the {\it Gaia} DR4 epoch astrometry and our RV measurements. 
The astrometric model combines the standard five-parameter single-star model with a Keplerian orbital model,
\begin{equation}
w_{\mathrm{ss}} = (\Delta\alpha^{\star} + \mu_{\alpha^{\star}} t)\sin\psi
+ (\Delta\delta + \mu_{\delta} t)\cos\psi
+ \varpi f_{\varpi} + w_{\mathrm{k}},
\label{eq:wss}
\end{equation}
where $\Delta\alpha^{\star}$ and $\Delta\delta$ are the positional offsets from the reference position, with $\Delta\alpha^{\star} \equiv \Delta\alpha\cos\delta$; 
$\mu_{\alpha^{\star}}$ and $\mu_{\delta}$ are the corresponding proper motions; 
$\psi$ is the Gaia scan angle;
$\varpi$ and $f_{\varpi}$ denote the parallax and the parallax factor, respectively.

The Keplerian orbital model $w_{\mathrm{k}}$ was written in terms of the Thiele--Innes parameters,
\begin{equation}
w_{\mathrm{k}} = (BX + GY)\sin\psi + (AX + FY)\cos\psi,
\label{eq:wk}
\end{equation}
with
\begin{align}
A &= a_{0}(\cos\omega\cos\Omega - \sin\omega\sin\Omega\cos i), \label{eq:A}\\
B &= a_{0}(\cos\omega\sin\Omega + \sin\omega\cos\Omega\cos i), \label{eq:B}\\
F &= a_{0}(\sin\omega\cos\Omega + \cos\omega\sin\Omega\cos i), \label{eq:F}\\
G &= a_{0}(\sin\omega\sin\Omega - \cos\omega\cos\Omega\cos i), \label{eq:G}
\end{align}
where $a_{0}$ is the angular semi-major axis of the photocentre, $\omega$ the argument of pericentre, $\Omega$ the longitude of the ascending node, and $i$ the orbital inclination. 
The quantities $X$ and $Y$ describe the orbital position in elliptical rectangular coordinates,
\begin{align}
X &= \cos E - e, \label{eq:X}\\
Y &= \sqrt{1-e^{2}}\,\sin E, \label{eq:Y}
\end{align}
where $E$ is the eccentric anomaly and $e$ the orbital eccentricity.

In the joint fit, we adopted the gravitational mass of the visible star, estimated from the LAMOST and APOGEE atmospheric parameters, as a prior. 
The best-fitting results of the joint fit are listed in Table \ref{tab:joint_fit}. 
We obtained an orbital inclination of ${\sim}94^{\circ}$, consistent with the estimate from the NTBO table. 
With this updated inclination, the neutron star mass is constrained to 1.7--2.5\,$M_{\odot}$, with a best estimate of $1.99^{+0.09}_{-0.09} M_{\odot}$ from the Bayesian inference.

\begin{table*}
\centering
\caption{Best-fitting parameters from the joint fit.}
\label{tab:joint_fit}
\small
\setlength{\tabcolsep}{4pt}
\begin{tabular}{llccccc}
\hline\hline
Parameter & Unit & APOGEE DR17 & APOGEE DR19 & LAMOST LRS & LAMOST MRS & LAMOST LRS  \\
 &  & (ASPCAP) & (ASPCAP) & (LASP) & (LASP) & (DD-Payne) \\
\hline
$P$                  & day        & $1217.15^{+2.25}_{-2.21}$ & $1217.09^{+2.26}_{-2.19}$ & $1217.09^{+2.24}_{-2.20}$ & $1217.12^{+2.25}_{-2.21}$ & $1217.07^{+2.27}_{-2.19}$ \\
$K$                  & km/s & $16.66^{+0.13}_{-0.14}$ & $16.67^{+0.13}_{-0.14}$ & $16.67^{+0.13}_{-0.13}$ & $16.67^{+0.13}_{-0.14}$ & $16.67^{+0.13}_{-0.14}$ \\
$e$                  &     & $0.0853^{+0.0082}_{-0.0083}$ & $0.0852^{+0.0081}_{-0.0082}$ & $0.0854^{+0.0081}_{-0.0082}$ & $0.0852^{+0.0081}_{-0.0082}$ & $0.0854^{+0.0081}_{-0.0082}$ \\
$\omega$             & deg        & $35.4^{+4.8}_{-4.8}$ & $35.2^{+4.8}_{-4.7}$ & $35.2^{+4.7}_{-4.7}$ & $35.3^{+4.7}_{-4.8}$ & $35.2^{+4.7}_{-4.7}$ \\
$T_{\mathrm{p}}$     & JD         & $2456753.7^{+14.4}_{-14.4}$ & $2456753.3^{+14.3}_{-14.2}$ & $2456753.2^{+14.2}_{-14.1}$ & $2456753.5^{+14.3}_{-14.4}$ & $2456753.2^{+14.2}_{-14.2}$ \\
$i$                  & deg        & $93.91^{+0.51}_{-0.51}$ & $93.91^{+0.51}_{-0.50}$ & $93.91^{+0.51}_{-0.51}$ & $93.90^{+0.51}_{-0.51}$ & $93.90^{+0.50}_{-0.51}$ \\
$\Omega$             & deg        & $71.46^{+0.54}_{-0.53}$ & $71.45^{+0.53}_{-0.53}$ & $71.47^{+0.53}_{-0.53}$ & $71.46^{+0.53}_{-0.53}$ & $71.46^{+0.53}_{-0.52}$ \\
$M_{\mathrm{c}}$     & $M_{\odot}$ & $1.86^{+0.15}_{-0.16}$ & $1.96^{+0.15}_{-0.16}$ & $2.14^{+0.21}_{-0.22}$ & $1.98^{+0.23}_{-0.25}$ & $2.22^{+0.26}_{-0.29}$ \\
$a_{0}$              & mas        & $1.2062^{+0.0134}_{-0.0133}$ & $1.2062^{+0.0134}_{-0.0134}$ & $1.2063^{+0.0134}_{-0.0134}$ & $1.2062^{+0.0134}_{-0.0133}$ & $1.2063^{+0.0133}_{-0.0133}$ \\
$A$                  & mas        & $0.357^{+0.018}_{-0.019}$ & $0.358^{+0.017}_{-0.019}$ & $0.358^{+0.017}_{-0.019}$ & $0.357^{+0.017}_{-0.019}$ & $0.358^{+0.017}_{-0.019}$ \\
$B$                  & mas        & $0.917^{+0.054}_{-0.061}$ & $0.919^{+0.053}_{-0.060}$ & $0.919^{+0.053}_{-0.060}$ & $0.918^{+0.055}_{-0.060}$ & $0.920^{+0.053}_{-0.060}$ \\
$F$                  & mas        & $-0.158^{+0.032}_{-0.031}$ & $-0.157^{+0.031}_{-0.031}$ & $-0.157^{+0.031}_{-0.031}$ & $-0.158^{+0.032}_{-0.031}$ & $-0.157^{+0.031}_{-0.031}$ \\
$G$                  & mas        & $-0.683^{+0.079}_{-0.075}$ & $-0.681^{+0.078}_{-0.074}$ & $-0.681^{+0.078}_{-0.074}$ & $-0.682^{+0.080}_{-0.074}$ & $-0.680^{+0.078}_{-0.074}$ \\
$\varpi$             & mas        & $0.6480^{+0.0078}_{-0.0077}$ & $0.6479^{+0.0078}_{-0.0077}$ & $0.6479^{+0.0078}_{-0.0077}$ & $0.6479^{+0.0077}_{-0.0078}$ & $0.6479^{+0.0078}_{-0.0077}$ \\
$\Delta\alpha^{\star}$ & mas      & $0.289^{+0.016}_{-0.016}$ & $0.289^{+0.016}_{-0.016}$ & $0.289^{+0.016}_{-0.016}$ & $0.289^{+0.016}_{-0.016}$ & $0.289^{+0.016}_{-0.016}$ \\
$\Delta\delta$       & mas        & $0.078^{+0.011}_{-0.011}$ & $0.078^{+0.011}_{-0.011}$ & $0.078^{+0.011}_{-0.011}$ & $0.078^{+0.011}_{-0.011}$ & $0.078^{+0.011}_{-0.011}$ \\
$\mu_{\alpha^{\star}}$ & mas/yr & $4.0597^{+0.0079}_{-0.0079}$ & $4.0596^{+0.0079}_{-0.0079}$ & $4.0596^{+0.0079}_{-0.0079}$ & $4.0597^{+0.0078}_{-0.0079}$ & $4.0596^{+0.0079}_{-0.0079}$ \\
$\mu_{\delta}$       & mas/yr & $-6.3975^{+0.0067}_{-0.0067}$ & $-6.3975^{+0.0067}_{-0.0067}$ & $-6.3975^{+0.0067}_{-0.0067}$ & $-6.3975^{+0.0067}_{-0.0067}$ & $-6.3975^{+0.0067}_{-0.0067}$ \\
\hline
\end{tabular}
\end{table*}

However, the formal uncertainty on the updated inclination is only ${\sim}0.5^{\circ}$, which may be largely underestimated, as it reflects only the statistical error of the fitting method.
%
We therefore artificially inflated the inclination uncertainty to $5^{\circ}$ and $10^{\circ}$, comparable to the value reported by \cite{2026SciA...12g3307Z}. 
For an inclination uncertainty of $5^{\circ}$, the mass of the neutron star lies in the range 1.7--2.5\,$M_{\odot}$, with a best estimate of $2.02^{+0.08}_{-0.09} M_{\odot}$. 
For an uncertainty of $10^{\circ}$, the corresponding range is 1.7--2.6\,$M_{\odot}$, with a best estimate of $2.06^{+0.10}_{-0.09} M_{\odot}$. 
Consequently, the unseen companion in J0008+0128 remains a possible supermassive ($>2\,M_{\odot}$) neutron star.

\section{Summary}

In this comment, we first examined in detail whether the mass estimate from DistMass could be used as a reliable mass estimate for a single giant. 
Using the APOKASC-3 sample, we found that DistMass systematically underestimates stellar masses. 
We therefore concluded that the gravitational mass reported by \cite{2026SciA...12g3307Z}, derived from well-calibrated atmospheric parameters and inflated errors, remains the most reliable mass estimate currently available for the giant in J0008+0128.

Based on the epoch astrometry of {\it Gaia} DR4, we re-performed a joint fit to the astrometric and RV data. 
The best-fitting solution yields an orbital inclination of $\sim94^{\circ}$ for J0008+0128, consistent with the value in the NTBO table. 
Adopting this inclination, we obtained an unseen companion with a best-estimate mass of 2--2.1 $M_{\odot}$.

Overall, the orbital inclination inferred from the {\it Gaia} DR4 epoch astrometry is slightly higher than that reported by \cite{2026SciA...12g3307Z}, which leads to a lower mass for the companion. 
However, with a mass of 2--2.1 $M_{\odot}$, the unseen companion in J0008+0128 remains a plausible supermassive neutron star candidate.

\bibliography{main}{}
\bibliographystyle{aasjournal}

\end{document}